\pdfoutput=1
\documentclass[sigconf, screen, nonacm]{acmart}

\makeatletter
\renewcommand{\@authorfont}{\Large} 
\renewcommand{\@affiliationfont}{\normalsize}
\makeatother
\AtBeginDocument{%
  }

\begin{document}

\title{LexBench-Web-Fetch: A Live-Web Content Acquisition Benchmark for Agent-Oriented Browsers and Web Tools}
\titlenote{Preprint. Under review.}

% and Web Tools


\author{Siqi Mai}
\authornote{Equal contribution.}
\affiliation{%
  \institution{Lexmount AI}
  \city{Beijing}
  \country{China}}
\email{siqi.mai@lexmount.com}

\author{Chao Bian}
\authornotemark[2]
\affiliation{%
  \institution{Tsinghua University}
  \city{Beijing}
  \country{China}}
\email{bianc18@mails.tsinghua.edu.cn}

\author{Baohan Mi}
\affiliation{%
  \institution{Lexmount AI}
  \city{Beijing}
  \country{China}}
\email{baohan.mi@lexmount.com}

\author{Linkai Liang}
\correspondingauthor
\affiliation{%
  \institution{Lexmount AI}
  \city{Beijing}
  \country{China}}
\email{kevin.liang@lexmount.com}

\renewcommand{\shortauthors}{Siqi Mai, Chao Bian, Baohan Mi, and Linkai Liang}

\begin{abstract}
As LLM-based agents advance in autonomous search, web browsing, and tool use, browsers and web tools have become critical infrastructure connecting agents to the open Web.
To systematically evaluate their capabilities, we introduce \href{https://github.com/lexmount/webstone}{\textbf{Webstone}}, an open evaluation framework supporting end-to-end evaluation across multiple tracks, benchmarks, and methods, with metrics for effectiveness, latency, and cost where applicable.
Despite recent progress in static HTML extraction and end-to-end web agent evaluation, live-web content acquisition remains insufficiently evaluated as a standalone capability.
Furthermore, a successful web request does not necessarily guarantee the delivery of usable content.
To address these limitations, we present \href{https://huggingface.co/datasets/Lexmount/LexBench-Web-Fetch}{\textbf{LexBench-Web-Fetch}} (LB-WF), a live-web content acquisition benchmark within Webstone's Web Fetch track.
Its v5.0.0 release comprises 532 tasks across eight categories, covering static, dynamic, popular and access-restricted webpages, as well as articles, documents, embedded webpage media, and direct media files.
Beyond HTTP status codes and text similarity, LB-WF employs task-specific acceptance contracts to programmatically verify the delivered text, structured records, resource links, and files under two evaluation scopes, namely main and full content.
Experiments with five browser-based web-fetching configurations reveal substantial discrepancies between request success and task-compliant content delivery, as well as considerable performance variations across task categories.
Through versioned benchmark \href{https://huggingface.co/Lexmount}{resources} and a publicly maintained \href{https://webstone.lexmount.io}{leaderboard}, Webstone facilitates transparent, auditable, and multidimensional comparisons of agent-oriented browsers and web tools.
\end{abstract}




% \received{17 December 2026}
% \received[revised]{XX XX 2027}
% \received[accepted]{XX XX 2027}

\maketitle

\section{Introduction}

\begin{figure}[htbp]
    \centering
    \includegraphics[width=0.9\columnwidth]{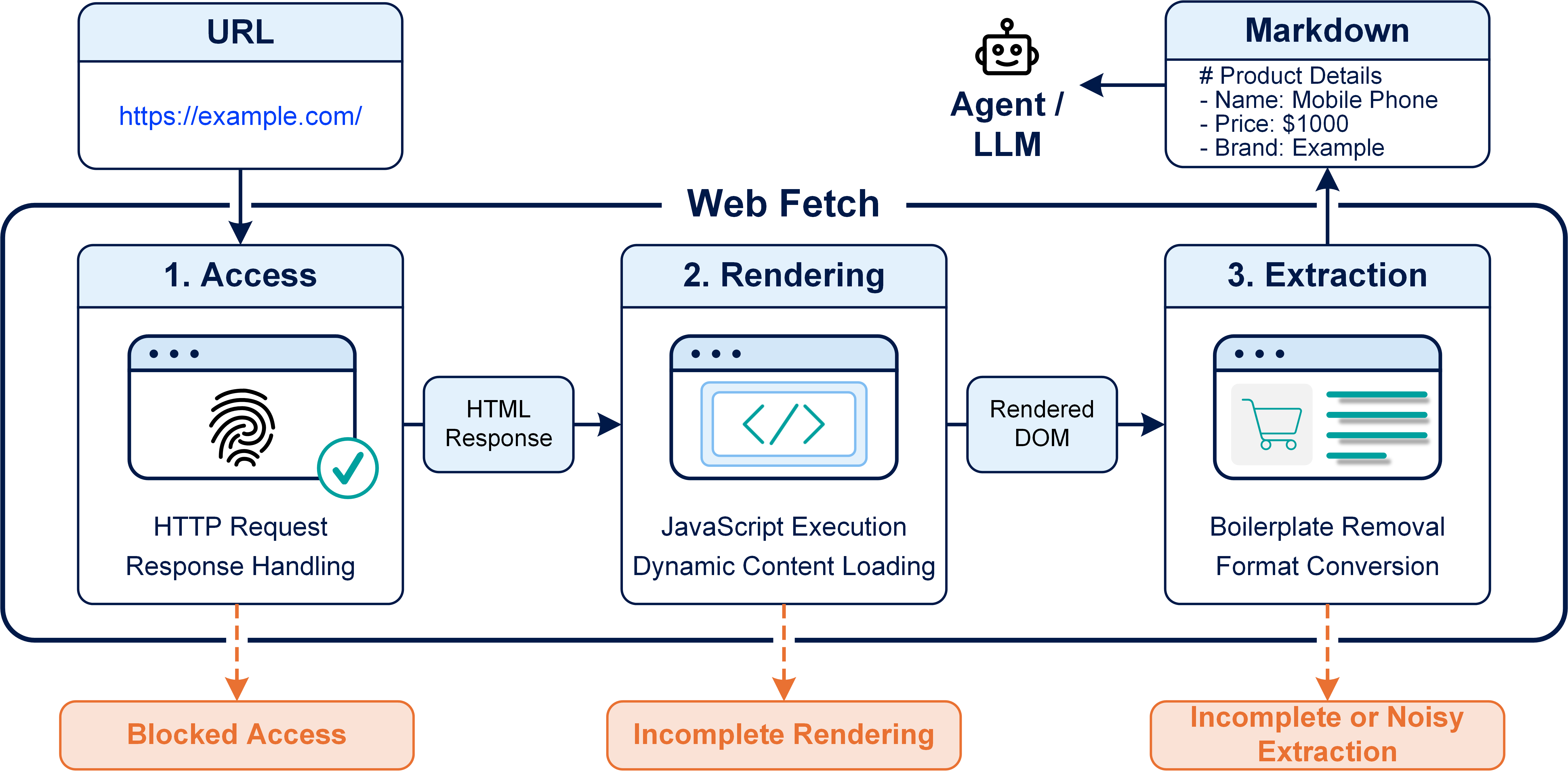}
    \vspace{-0.1cm}
    \caption{Overview of a typical browser-based web-fetching pipeline for agents, with Markdown as an example output format. Failures at any stage may compromise the availability, completeness, or quality of the retrieved content.}
    \label{fig:webfetch}
\end{figure}

Recent advances in large language models (LLMs) have facilitated the development of autonomous agents capable of invoking external tools, accessing up-to-date information, and executing complex tasks \cite{yao2023react, wang2024agent_survey}.
Across applications such as deep research, open-domain question answering, retrieval-augmented generation (RAG), and automated workflows, the live Web serves as a critical source of external knowledge for LLM-based agents \cite{Lewis2020RAG, Nakano2021WebGPT, Wei2025BrowseComp}.
These applications depend on reliable \textit{web fetching}, which retrieves task-relevant content from target URLs and transforms it into model-consumable representations, such as Markdown or structured records, as illustrated in Fig.~\ref{fig:webfetch}.

\vspace{-0.1cm}

\vspace{-0.1cm}

The web fetching pipeline faces three major challenges.
First, accessing the live Web is complicated by network failures, access restrictions, anti-bot mechanisms, and geoblocking \cite{McDonald2018geoblocking, Gundelach2026Bot}. 
Even an HTTP \texttt{200 OK} response may contain a CAPTCHA challenge or login wall rather than the requested content.
Second, modern websites rely heavily on JavaScript, asynchronous requests, and iframes for dynamic rendering, such that the initial HTML may be insufficient for complete content acquisition \cite{Brunelle2016JavaScript}.
Third, even after a webpage loads successfully, downstream extraction and format conversion may omit essential elements including text, code, formulas, tables, and media resources, or introduce irrelevant boilerplate \cite{Baroni2008Cleaneval, Liu2025Dripper, Foley2026WCXB}.
Failures at any of these stages deprive downstream models of critical evidence, and these risks arise independently of agent reasoning, highlighting the need for dedicated evaluation at the browsing infrastructure level.
Moreover, diverse real-world agentic workloads require different content scopes, from primary content to comprehensive page representations and embedded resources.
Beyond acquisition fidelity, retrieval latency and operational cost are also critical considerations for practical deployment, motivating the multidimensional evaluation.

Existing benchmarks approach web fetching from two distinct directions.
One line of work, represented by CleanEval \cite{Baroni2008Cleaneval}, WebMainBench \cite{Liu2025Dripper}, and WCXB \cite{Foley2026WCXB}, evaluates content extraction from static HTML documents, without directly capturing live-web access restrictions, dynamic rendering, or retrieval latency.
The other, exemplified by Mind2Web \cite{Mind2Web} and WebArena \cite{WebArena}, focuses on agent-level action prediction and interactive task execution, respectively, without explicitly isolating web content acquisition capabilities.
Consequently, reliable and task-compliant content acquisition from the live Web remains insufficiently evaluated.

To facilitate systematic evaluation of agent-oriented browsers and web tools, we introduce \textbf{Webstone}, an open evaluation framework supporting multiple tracks, benchmarks, and methods. 
Within Webstone's Web Fetch track, this paper focuses on \textbf{LexBench-Web-Fetch} (LB-WF), a live-web content acquisition benchmark designed to address the aforementioned limitations. 
Our main contributions are summarized as follows:

\begin{itemize}
    \item We introduce \textbf{Webstone}, an open and extensible evaluation framework for agent-oriented browsers and web tools, supporting end-to-end execution, scoring, and report generation across multiple tracks, benchmarks, and methods.
    Its public leaderboard facilitates multidimensional comparisons of effectiveness, latency, and cost where applicable.
    \item We present \textbf{LB-WF}, a live-web content acquisition benchmark comprising 532 tasks across 8 categories that cover diverse content types, access conditions, and rendering and delivery requirements.
    It employs task-specific acceptance contracts to programmatically validate delivered content without relying on an LLM judge for primary task scoring.
    \item We conduct empirical evaluations of 5 browser-based web-fetching configurations, revealing discrepancies between request success and task-compliant content delivery.
    We release versioned task definitions and evaluation resources to support transparent and auditable comparisons, with an evaluation skill for automated benchmarking and reporting.
\end{itemize}

\vspace{-0.2cm}

\section{Webstone Evaluation Framework}

As an open and extensible evaluation framework for browsers, web tools, and browser agents, Webstone decouples method execution from benchmark definitions and scoring rules through a modular architecture, enabling different methods to be evaluated under consistent conditions.
It provides a unified workflow for task execution, evidence collection, scoring, and report generation, facilitating multidimensional comparisons of effectiveness, latency, and operational cost where applicable.
Webstone currently supports six evaluation tracks: Web Fetch for web content acquisition, Web Search for information retrieval, Web Extract for structured field extraction, Trajectory Replay for executing predefined browser action sequences, CAPTCHA for browser challenge handling, and Browser Use for autonomous browser agents.
Each track accommodates multiple benchmarks with task-specific evaluation protocols.

Evaluation results are publicly accessible through the Webstone leaderboard (\url{https://webstone.lexmount.io}), which provides versioned benchmark results, multidimensional performance comparisons across methods, and evaluation reports, supporting transparent comparison and continuous evaluation under practical deployment requirements.

\section{LexBench-Web-Fetch Benchmark}

Within the Webstone evaluation framework, this paper focuses on LB-WF, a benchmark under the Web Fetch track designed to assess task-compliant content acquisition from the live Web. 
To complement LB-WF's evaluation of live-web content acquisition, the Web Fetch track also integrates LexBench-WebMainBench (LB-WMB), a reference-corrected edition of WebMainBench \cite{Liu2025Dripper} comprising 545 frozen HTML documents, for evaluating main-content extraction.

\subsection{Problem Formulation}

Given a target URL, the evaluated web-fetching method retrieves and delivers the corresponding content, which may include text, structured records, resource links, or files.
Formally, we define the evaluation task set as 
$\mathcal{D} \! = \! \{(u_i, \mathcal{C}_i, g_i)\}_{i=1}^{N}$, 
where $u_i$, $\mathcal{C}_i$, and $g_i$ denote the target URL, acceptance contract, and task category, respectively.
Each task supports two evaluation scopes, $q \! \in \! \{ \text{main}, \text{full}\}$, with corresponding acceptance contracts $\mathcal{C}_i \! = \! \{c_i^{(\text{main})}, c_i^{(\text{full})}\}$.

For an evaluated web-fetching method $M$, the delivered output is denoted as $y_i \! = \! M(u_i)$.
A programmatic evaluator $E$ then determines task success under the selected scope, $s_i^{(q)} \! = \! E(y_i, c_i^{(q)}) \! \in \! \{ 0, 1\}$, where $1$ indicates that the acceptance contract is satisfied and $0$ indicates failure.
Unlike evaluation based solely on text similarity, LB-WF accommodates heterogeneous output formats while verifying whether the delivered content satisfies predefined task-specific requirements.

\subsection{Benchmark Construction}

LB-WF has evolved from an initial collection of 430 tasks across 7 categories to 532 tasks across 8 categories.
The v2.x releases expanded task coverage with article tasks, while v3.0.0 refined the benchmark to 530 tasks.
The v4.x releases updated outdated URLs, acceptance contracts, and retrieval metadata to maintain benchmark validity under evolving web conditions.
Version 5.0.0 further refined task categorization and added two tasks while retaining all existing ones.
Static web tasks serve as a baseline, while tasks targeting dynamic, popular, and access-restricted websites capture practical challenges in live-web retrieval.
Article, document, and media tasks further broaden content diversity.
This paper adopts v5.0.0, whose task distribution is summarized in Table~\ref{tab:lexbench_webfetch}.

\begin{table}[htbp]
  \caption{Task distribution of LexBench-Web-Fetch v5.0.0.
  }
  \label{tab:lexbench_webfetch}
  \centering
  \footnotesize
  \setlength{\tabcolsep}{3pt}
  \begin{tabular}{p{0.23\columnwidth}cp{0.63\columnwidth}}
    \toprule
    \textbf{Category} & \textbf{Tasks} & \textbf{Representative Content}\\
    \midrule
    Static webpages (SW) &
    102 &
    Webpage bodies, technical documentation, and
    structured records with task-relevant content. \\
    \midrule
    Dynamic webpages (DW) &
    100 &
    Dynamically rendered content, including client-side rendered records and asynchronously loaded data. \\
    \midrule
    Popular websites (PW) &
    100 &
    Stable, task-relevant content, named records,
    and associated links on widely used websites. \\
    \midrule
    Access-restricted websites (ARW) &
    100 &
    Target content at URLs with previously observed
    access restrictions. \\
    \midrule
    Documents (D)&
    10 &
    Complete document text, including embedded content,
    tables, and appendices. \\
    \midrule
    Embedded webpage media (EWM) &
    17 &
    Image and video resources, links, and metadata
    (media understanding is excluded). \\
    \midrule
    Direct media files (DMF) &
    3 &
    Complete image and video files delivered under
    task-specific file contracts. \\
    \midrule
    Articles (A) &
    100 &
    Article bodies, titles, requested initial comments,
    and post collections. \\
    \midrule
    \textbf{Total} & \textbf{532} & \\
    \bottomrule
  \end{tabular}
\end{table}

Benchmark construction follows three principles:
(1) \textbf{Realistic web conditions}.
Tasks target live URLs rather than frozen HTML inputs, reflecting real-world access and rendering conditions.
(2) \textbf{Diversity}.
Tasks span multiple languages, heterogeneous content types, and diverse retrieval challenges across popular global websites and social media platforms.
(3) \textbf{Scoring stability}.
Versioned acceptance contracts and associated references prioritize persistent content, structural properties, and verifiable resources over transient information such as short-term prices and trending rankings.

\subsection{Acceptance Contract}

LB-WF employs task-specific acceptance contracts to programmatically assess delivered content along four verification dimensions, as shown in Table~\ref{tab:verification_dimensions}.
A task passes only when its applicable mandatory requirements are satisfied.

\begin{table}[htbp]
  \caption{Verification dimensions and representative acceptance checks in LB-WF.}
  \label{tab:verification_dimensions}
  \centering
  \footnotesize
  \setlength{\tabcolsep}{4pt}
  \renewcommand{\arraystretch}{1.15}
  \begin{tabular}{p{0.15\columnwidth}p{0.78\columnwidth}}
    \toprule
    \textbf{Dimension} & \textbf{Acceptance Checks} \\
    \midrule
    Body &
    Stable text anchors, required facts, and reference-region coverage.
    \\
    \midrule
    Structure &
    Required fields, field associations, required destination URLs,
    record counts, and uniqueness. \\
    \midrule
    Resource &
    Media URLs and correspondence to predefined resource targets. \\
    \midrule
    File &
    Delivered file bytes, signatures, length, and integrity checks. \\
    \bottomrule
  \end{tabular}
\end{table}

For example, a successful request returning only an empty rendering shell fails when the contract requires primary content or dynamically loaded records.
Likewise, returning page text without required media links fails the corresponding resource checks.
These contracts identify observable content-delivery failures, while retained execution evidence supports further diagnosis.

LB-WF supports two evaluation scopes. 
The main-content scope focuses on task-relevant primary content and core records, whereas the full-content scope may additionally require specified surrounding elements, controls, metadata, or comments.
Both scopes retain task-specific delivery requirements, with each using a predefined acceptance profile to enable reproducible scoring of saved outputs under fixed references and evaluation rules.

\subsection{Evaluation Metrics}

Let $r_i \in \{0,1\}$ indicate whether the request succeeds and $s_i^{(q)} \in \{0,1\}$ denote whether the delivered content satisfies the acceptance contract under evaluation scope $q$.
We define the request success rate (RSR) and task success rate (TSR) as 
\begin{equation}
    \mathrm{RSR} = \frac{1}{N}\sum\nolimits_{i=1}^{N}r_i, \quad
    \mathrm{TSR}^{(q)} = \frac{1}{N}\sum\nolimits_{i=1}^{N}s_i^{(q)}. \notag
\end{equation}
Their difference, $\Delta^{(q)} \! = \! \mathrm{RSR} \! - \! \mathrm{TSR}^{(q)}$, quantifies the gap between request success and task-compliant content delivery.

For each category $g$, we further define the category-specific TSR as $\mathrm{TSR}_g^{(q)} = \frac{1}{|I_g|}\sum_{i\in I_g}s_i^{(q)}$, where $I_g$ is the set of tasks belonging to category $g$.
In line with Webstone's multidimensional evaluation design, we also report mean retrieval latency to characterize the trade-off between acquisition effectiveness and efficiency.

\section{Experiments}

We evaluate five representative locally deployed browser-based web-fetching configurations, involving \href{https://github.com/lexmount/moli}{Moli} (v1.1.31), 
\href{https://github.com/chromium/chromium}{Chromium} (v156.0.8078.108), \href{https://github.com/lightpanda-io/browser}{Lightpanda} (v1.0.6),
\href{https://github.com/h4ckf0r0day/obscura}{Obscura} (v0.2.8), and
\href{https://github.com/cloudflare/kitesurf}{Kitesurf} (Beta).
Moli, Lightpanda, and Obscura provide native Markdown extraction, while Chromium uses \texttt{node-html-markdown} for HTML-to-Markdown conversion.
Kitesurf retrieves content via a local Chrome DevTools Protocol (CDP) interface.
The comparison therefore evaluates complete web-fetching configurations rather than isolated browser engines.

\subsection{Evaluation on LexBench-Web-Fetch}

To assess real-world web-fetching capabilities, the five configurations are evaluated on 532 tasks of LB-WF v5.0.0 under the main-content scope.
Each retrieval attempt is subject to a 45-second timeout, with at most one retry following a failed attempt.
All configurations use identical timeout settings, retry criteria, and task acceptance contracts.
Table~\ref{tab:browser_performance} summarizes the results.

\begin{table}[htbp]
  \caption{Performance comparison on LB-WF v5.0.0. Category-level entries denote the number of passed tasks.}
  \label{tab:browser_performance}
  \centering
  \scriptsize
  \setlength{\tabcolsep}{2pt}
  \renewcommand{\arraystretch}{1.15}
  \resizebox{\columnwidth}{!}{%
  \begin{tabular}{lccccccccccc}
    \toprule
    \textbf{Category /} &
    \textbf{SW} &
    \textbf{DW} &
    \textbf{PW} &
    \textbf{ARW} &
    \textbf{D} &
    \textbf{EWM} &
    \textbf{DMF} &
    \textbf{A} &
    \textbf{TSR} &
    \textbf{RSR} &
    \textbf{Mean Latency} \\
    \textbf{Configurations} & (102) & (100) & (100) & (100) & (10) 
    & (17) & (3) & (100) & (\%) & (\%) & (ms) \\
    \midrule
    Moli & \textbf{91} & \textbf{80} & 53 & \textbf{72} & 0 & \textbf{13} & \textbf{3} & \textbf{90} & \textbf{75.56} & \textbf{97.37} & 11,385 \\
    Chromium   & 89 & 71 & \textbf{57} & 15 & 0 & 10 & 1 & 69 & 58.65 & \textbf{97.37} & \textbf{5,113} \\
    Lightpanda & 83 & 57 & 55 & 24 & 0 & 9 & \textbf{3} & 77 & 57.89 & 95.11 & 15,621 \\
    Obscura    & 87 & 44 & 56 & 16 & 0 & 11 & \textbf{3} & 84 & 56.58 & 94.92 & 11,322 \\
    Kitesurf   & 71 & 30 & 22 & 18 & \textbf{1} & 11 & 1 & 77 & 43.42 & 96.05 & 12,829 \\
    \bottomrule
  \end{tabular}%
  }
\end{table}

\begin{figure}[htbp]
    \centering
    \includegraphics[width=0.7\linewidth]{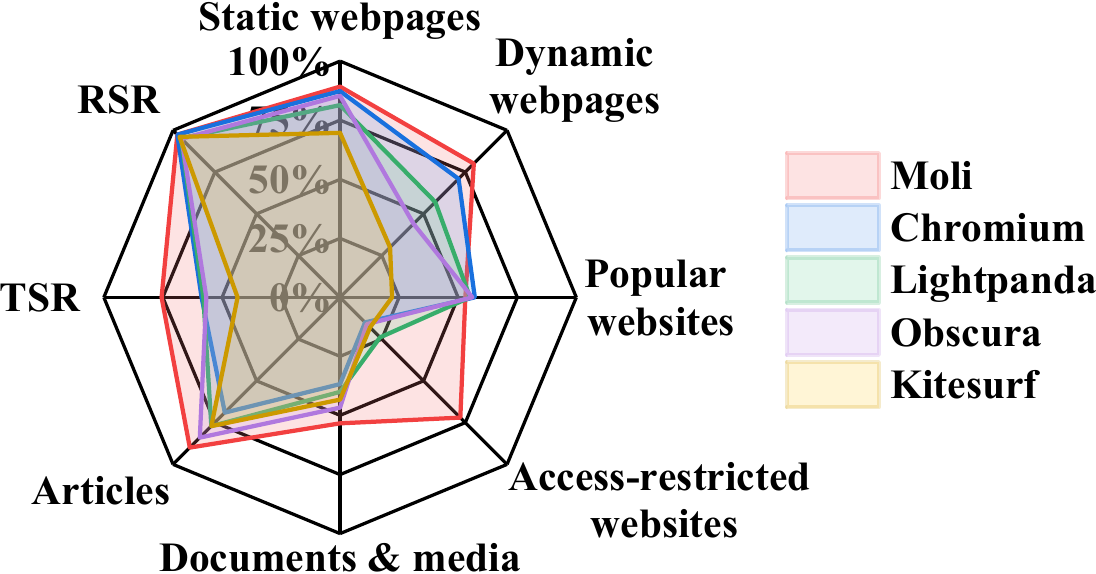}
    \caption{Overall RSR, overall TSR, and category-specific TSRs of five web-fetching configurations on LB-WF. Document and media tasks are grouped for visualization.}
    \label{fig:radar}
\end{figure}

Moli achieves the highest TSR (75.56\%), passing 90 more tasks than the runner-up, primarily owing to its superior performance on challenging tasks, particularly those involving access-restricted websites, as illustrated in Fig.~\ref{fig:radar}. 
Despite relatively similar RSRs, the five configurations exhibit substantial variations in TSRs and considerable gaps between the two metrics. 
Notably, Kitesurf achieves an RSR of 96.05\% but a TSR of only 43.42\%, yielding a gap of 52.63 percentage points and highlighting the limitations of relying solely on request success to assess content delivery. 
The generated per-task reports further facilitate failure diagnosis and guide subsequent system improvements.

\subsection{Evaluation on LexBench-WebMainBench}

\begin{figure}[htbp]
    \centering
    \includegraphics[width=1.0\linewidth]{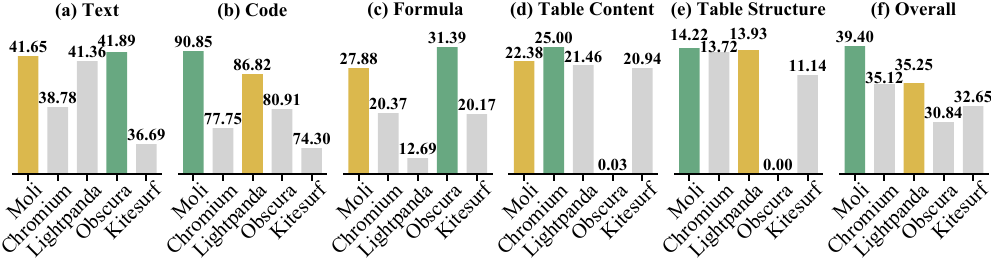}
    \caption{Main-content extraction performance on LB-WMB.}
    \label{fig:webmainbench}
\end{figure}

To complement the evaluation on LB-WF, we further assess the five configurations on LB-WMB, which measures content extraction performance across five dimensions, including text, code, formula, table content, and table structure, with the overall score computed as their unweighted arithmetic mean.
As shown in Fig.~\ref{fig:webmainbench}, Moli achieves the highest overall score (39.40), ranking first in code and table structure, and second in the remaining three dimensions.

\section{Resource Availability and Reproducibility}

LB-WF is publicly available at \url{https://huggingface.co/datasets/Lexmount/LexBench-Web-Fetch}, while the Webstone evaluation framework, scoring implementation, and documentation are available at \url{https://github.com/lexmount/webstone}.
Both resources are distributed under the Apache License 2.0, with third-party content remaining subject to its original licenses and applicable terms of use.
The public \href{https://webstone.lexmount.io/}{leaderboard} provides transparent comparative evaluation results.

Furthermore, Webstone provides \href{https://github.com/lexmount/webstone\#quickstart}{quick-start documentation}, standardized adapters, and an \href{https://github.com/lexmount/webstone/blob/main/.agents/skills/webstone/SKILL.md}{evaluation skill} for automated benchmarking, scoring, reporting, and result submission.
The experiments in this work adopt the v5.0.0 release of LB-WF.
Versioned task definitions, reference bindings, and retained execution evidence support auditable evaluation and reproducible scoring.
Live retrieval outcomes may nevertheless vary with website updates and network conditions.

We commit to maintaining the Webstone framework and its public leaderboard, as well as its benchmarks, including LB-WF, through versioned releases, documented source corrections, and the preservation of historical benchmark editions.
Community contributions and issue reporting through GitHub support continued resource improvement and long-term sustainability.

\section{Ethical Use of Data}

LB-WF uses web resources identified by source URLs, with task-specific annotations and reference bindings.
Evaluation should respect applicable website access policies, privacy requirements, copyright restrictions, and reasonable request rates.
Access-restricted tasks are intended to assess retrieval capabilities, not to encourage circumvention of access controls.
Third-party content remains subject to its original licensing and usage terms.

Website selection may introduce linguistic, geographic, and content-type biases.
To mitigate annotation errors, multiple LLMs and AI agents are employed for live-web reference acquisition, task-level annotation, and independent source verification.
Acceptance contracts are iteratively refined through cross-checking against independently collected source evidence.
A subsequent human audit covering more than 10\% of all tasks found that all reviewed machine-generated scoring criteria met the expected requirements, providing preliminary evidence of annotation reliability.
For responsible use of the benchmark, users should respect third-party licensing terms and avoid
misuse of the retrieved content.

\section{Conclusion and Future Work}

We introduce Webstone, an open evaluation framework for agent-oriented browsers and web tools, supporting multidimensional benchmarking across multiple tracks, benchmarks, and methods. 
Within the Web Fetch track of this framework, we present LB-WF, a benchmark for evaluating live-web content acquisition.
Through heterogeneous live-web retrieval tasks, scope-specific acceptance contracts, and programmatic scoring mechanisms, LB-WF complements existing static HTML extraction and end-to-end web agent benchmarks.
Experiments with five browser-based configurations reveal substantial gaps between request success and task-compliant content delivery.
Category-level results further highlight performance bottlenecks in the evaluated systems.
LB-WF thus provides an open foundation for transparent and interpretable comparisons, guiding the continuous improvement of browsers and web-fetching tools.
Future work will focus on maintaining benchmark sustainability through continuous source verification, versioned updates, and refinement of acceptance contracts, while expanding benchmark coverage across evaluation tracks and supporting diverse web tools and execution environments.

\bibliographystyle{ACM-Reference-Format}
\bibliography{sample-base}


\end{document}